\pdfoutput=1
\documentclass[twocolumn]{USG}

\usepackage[numbers,sort&compress]{NJDnatbib}
\setcitestyle{square}
\usepackage[print-unity-mantissa=false, separate-uncertainty=true]{siunitx}
\usepackage{derivative}
\usepackage{isomath}
\usepackage{etoolbox}
\hypersetup{
	colorlinks,
	linkcolor={blue!70!black},
	citecolor={blue!70!black},
	urlcolor={blue!70!black}
}

\makeatletter
\patchcmd{\@maketitle}{\includegraphics[width=26.5mm]{Wiley_logo.eps}}{}{}{\PackageError{arxiv}{logo patch failed}{}}
\patchcmd{\oddfoot@titlepage@info}{{\it \@journal}, \@copyyear;v\@volume:\@FirstPg--\@LastPg\\[-20pt]}{}{}{\PackageError{arxiv}{footer patch 1 failed}{}}
\patchcmd{\oddfoot@titlepage@info}{\href{https://doi.org/\thearticledoi}{https://doi.org/\thearticledoi}}{}{}{\PackageError{arxiv}{footer patch 2 failed}{}}
\patchcmd{\evenhead@headings@info}{{\pagenumfont{\itshape\@journal}, \@copyyear}}{}{}{\PackageError{arxiv}{even footer patch failed}{}}
\makeatother
\historydates{}

\newcommand{\lt}{\ell^\ast}
\newcommand{\lavgt}{\langle\tilde{\ell}^\ast\rangle}
\newcommand{\lz}{\ell_z}
\newcommand{\lxy}{\ell_{xy}}
\newcommand{\lxyt}{\tilde{\ell}^\ast_{xy}}
\newcommand{\lzt}{\tilde{\ell}^\ast_z}
\newcommand{\mus}{\mu_\text{s}}
\newcommand{\muspi}{\mu_{\text{s}, i}^\prime}

\begin{document}

\articletype{RESEARCH ARTICLE}
\journal{}
\articledoi{}
\authormark{PINI \textsc{et al.}}
\titlemark{Scattering in \textit{Cyphochilus} scales}
\title{Does the \textit{Cyphochilus} Beetle Really Have an Exceptionally Short Transport Mean Free Path?}
\author[1,2,4]{Ernesto Pini}
\author[1,2]{Vincenzo Spinoso}
\author[2]{Serena Salvestrini}
\author[1,2]{Simone Donato}
\author[2,3,4]{Diederik S. Wiersma}
\author[1,2,3]{Lorenzo Pattelli}
\address[1]{\orgname{Istituto Nazionale di Ricerca Metrologica (INRiM)}, \orgaddress{\postcode{10135}, \city{Turin}, \country{Italy}}}
\address[2]{\orgname{European Laboratory for Non-linear Spectroscopy (LENS)}, \orgaddress{\postcode{50019}, \city{Sesto Fiorentino}, \country{Italy}}}
\address[3]{\orgname{Istituto Nazionale di Ottica, Consiglio Nazionale delle Ricerche (CNR-INO)}, \orgaddress{\postcode{50019}, \city{Sesto Fiorentino}, \country{Italy}}}
\address[4]{\orgname{Dipartimento di Fisica e Astronomia, Universit\`a di Firenze}, \orgaddress{\postcode{50019}, \city{Sesto Fiorentino}, \country{Italy}}}
\corres{Ernesto Pini (\email{pinie@lens.unifi.it}); Lorenzo Pattelli, corresponding author (\email{l.pattelli@inrim.it})}
\abstract[Abstract]{The scales of the \textit{Cyphochilus} beetle are widely regarded as exceptional biophotonic structures, capable of producing high broadband reflectance despite being only a few \unit{\micro\meter} thick.
Their brightness is often attributed to a short transport mean free path, although the widely cited \qty{1.47}{\micro\meter} value was inferred using isotropic diffusion despite the visibly anisotropic internal structure.
Here, time- and space-resolved imaging measurements of a \textit{Cyphochilus} scale are analyzed with anisotropic Monte Carlo (MC), while finite-difference time-domain (FDTD) simulations are performed on a tomographic reconstruction.
Joint fits constrain the directional scattering parameters, which anisotropic diffusion theory maps to diffusion-equivalent transport mean free paths of about \qtylist{8.2;7.7}{\micro\meter} in plane and \qty{2.0}{\micro\meter} along the scale normal.
Whole-scale FDTD simulations predict decay and in-plane spreading consistent with the measurements, showing that high diffuse reflectance does not necessarily require an exceptionally short transport mean free path.
In a controlled slab comparison, redirecting scattering toward the scale normal raises reflectance from 0.44 to 0.58, comparable to nearly halving the transport mean free path of an equivalent isotropic slab.
These results establish directional scattering as an effective strategy to enhance diffuse reflectance while allowing long in-plane transport.}
\maketitle

\section{Introduction}
Thin, broadband diffuse reflectors lie at the core of several applications, including optical coatings, displays, and thermal-management surfaces, where high reflectance must be achieved with little material use \citep{cortese2015anisotropic, felicelli2022thin, zou2019biomimetic}.
The scales of the \textit{Cyphochilus} beetle are a striking example: although less than \qty{10}{\micro\meter} thick, they reflect more than \qty{60}{\percent} of light over a broad wavelength range through multiple scattering in a disordered network of chitin filaments ($n \approx 1.56$) \citep{burresi2014bright, cortese2015anisotropic, jacucci2019coherent, lee2020anisotropic}, and have inspired a vast number of related materials \citep{liu2021multi, lin2023hierarchically, qin2026foaming, zhao2026bioinspired, ma2026bioinspired, yu2022biomimetic, syurik2017bio, yu2023recent, he2024bioinspired}.

Previous works suggested that their structural anisotropy can redirect scattering toward the scale normal and thus contribute to the high reflectance, motivating designs that tune directional scattering rather than simply maximizing scattering in every direction \citep{cortese2015anisotropic, zou2019biomimetic, syurik2018bio, jacucci2019coherent, lee2020anisotropic}, and using structural anisotropy as an additional optimization parameter \citep{utel2019optimized, haataja2023topological}.
The high reflectance of scales only a few \unit{\micro\meter} thick has prompted attempts to infer their transport mean free paths from decay and transmission, spatial profiles, coherent backscattering, and optical simulations (Table~\ref{tab:literature}).

In particular, a widely cited \qty{1.47}{\micro\meter} value in the literature comes from an isotropic-diffusion fit, not a direct measurement of the microscopic scattering length along the scale normal.
Resorting to an isotropic model for visibly anisotropic materials has long been common practice \citep{kienle2007determination}, owing to the complexity of the anisotropic diffusion problem, the more difficult inversion procedure it entails, and the lack of established frameworks to describe it.

Several previous works attempted to account for the anisotropic structure of the scale. \citeauthor{cortese2015anisotropic} found that the total transmittance and the transmitted spatial profile could be reconciled only with an anisotropic diffusion tensor \citep{cortese2015anisotropic}, and later analyses of optical simulations and coherent backscattering retrieved directional transport lengths \citep{jacucci2019coherent, lee2020anisotropic}. However, these analyses rely on approximations that do not hold for direction-dependent scattering (Section~\ref{sec:degeneracy} and Table~\ref{tab:literature}), so that the reported lengths cannot be compared quantitatively.

These approximations do not affect the observations of strong reflectance, anisotropic spreading and coherent backscattering, but they limit the quantitative interpretation of the transport lengths inferred from them, which we report for completeness.
In anisotropic media, the macroscopic diffusion coefficients are independent in the diffusion equation, but each depends on scattering along all principal directions, and the isotropic similarity relation cannot be applied separately to infer microscopic lengths \citep{pini2024diffusion, pini2026generalized}.
Furthermore, the relevant scales and modeled regions also differ between studies, and results depend on thickness and boundary assumptions.

In this work, we therefore constrain the anisotropic scattering model using independent observables measured on the same specimen: the transmitted-light decay, which is mainly sensitive to transport across the scale thickness, and the in-plane growth of the mean square displacement (MSD) \citep{pattelli2016spatio, pini2024experimental}.
We fit these finite-scale measurements directly with anisotropic Monte Carlo (MC) simulations and compare them with an independent finite-difference time-domain (FDTD) calculation on a separate tomographic reconstruction.
We then use the generalized anisotropic diffusion equation (ADE) \citep{pini2026generalized} to interpret the fitted MC tensor in terms of bulk transport mean free paths.

Applied to a single \textit{Cyphochilus} scale at a probing wavelength of \qty{820}{\nano\meter}, the joint fit constrains all components of the anisotropic scattering tensor.
Applying the generalized ADE to that tensor gives bulk transport mean free paths of about \qtylist{8.2;7.7}{\micro\meter} in plane and \qty{2.0}{\micro\meter} along the normal.
Despite showing a transmittance decay rate comparable to that of the scale studied by \citet{burresi2014bright}, the anisotropic model analysis shows that its often-cited out-of-plane value of \qty{1.47}{\micro\meter} was significantly underestimated, and that the direction-averaged fitted effective transport mean free path exceeds \qty{5}{\micro\meter}.

To test these results independently of any transport model, we performed FDTD simulations directly on a published X-ray tomographic reconstruction of a \textit{Cyphochilus} scale \citep{burg2020xray}, which reproduce the measured observables without free parameters.
Finally, we show that redistributing a fixed amount of scattering from the planar directions toward the scale normal can increase reflectance as much as nearly halving the mean free path of an isotropic slab, which helps explain why previous isotropic analyses have systematically underestimated the out-of-plane mean free path.

\section{Results and Discussion}

\subsection{Previous determinations of the transport mean free path}
\label{sec:degeneracy}
Published estimates span different observables, specimens, and modeled thicknesses, so they are not a controlled comparison of one scale (Table~\ref{tab:literature}).
\citeauthor{burresi2014bright} inferred $\ell_{\text{iso}}^* = \qty{1.47(7)}{\micro\meter}$ by combining decay time and total transmittance with isotropic diffusion theory, and jointly estimated a filling fraction of $f=0.61$ \citep{burresi2014bright}.
\citeauthor{cortese2015anisotropic} likewise used an isotropic inversion for the transmission-derived $z$ length, finding supporting evidence for anisotropic spreading with an inferred ratio that varied with the assumed scale thickness \citep{cortese2015anisotropic}.
Neither scalar inversion measures an independent microscopic out-of-plane length.
In fact, in anisotropic media, each diffusion coefficient depends on the full scattering tensor \citep{pini2026generalized}.

An anisotropic diffusion framework \citep{han2020transport} was applied by \citet{lee2020anisotropic} to optical simulations of a beetle-scale tomogram, but the theory suffers from fundamental limitations.
Its leading angular-moment closure assumes an isotropic diffuse radiance at zero flux.
For a direction-dependent scattering rate $\mus(\mathbf{s})$, however, the homogeneous stationary radiance is proportional to $1/\mus(\mathbf{s})$, so that the closure fails to reproduce the bulk diffusion tensor of the corresponding random-walk model, even at $g=0$ \citep{han2020transport, lee2020anisotropic, pini2026generalized}.
The retrieval is also degenerate with respect to combinations of fit parameters: changing the boundary prescription shifts both fitted $L_{zz}^*$ and $K_{zz}$ while leaving their product $K_{zz}L_{zz}^*$ approximately unchanged.

At a probing wavelength of \qty{635}{\nano\meter}, \citeauthor{jacucci2019coherent} measured a coherent-backscattering signal and fitted it with a random-walk model \citep{jacucci2019coherent}.
Also in this case, the code used to analyze the measurements does not sample angles uniformly, which results in a spurious $D_z/D_x = 2$ even when the anisotropy parameter is set to one (i.e., no anisotropy).
At the fitted values, the supplied walk still predicts slightly faster diffusion along the normal ($D_z/D_x \approx 1.05$), despite the shorter out-of-plane step parameter.
Consequently, the reported $\lxy=\qty{1.40(9)}{\micro\meter}$ and $\lz=\qty{1.02(15)}{\micro\meter}$ \citep{jacucci2019coherent} remain quantitatively unreliable.

Besides modeling inconsistencies, several other differences are present which prevent a direct comparison between these previous works.
The probe wavelengths span \qtyrange{550}{900}{\nano\meter}, even though the measured reflectance of individual scales is nearly flat across this range, so that wavelength should not explain the full spread.
The filling fractions also refer to different estimates: $f=0.61$ was inferred jointly with $\lt$ by \citeauthor{burresi2014bright}, a local cryogenic tomographic volume gave $f=0.45(6)$, and intact-scale tomography gave $f=0.31(2)$ \citep{burresi2014bright, wilts2018evolutionary, burg2020xray}.
\citeauthor{burg2020xray} attributed the higher values reported from sectioned samples to network collapse and densification during sectioning, with independent works documenting radiation-induced deformation of beetle-scale samples \citep{odstrcil2019abinitio}.

In this context, the generalized ADE provides a consistent mapping from its specified anisotropic random-flight model to bulk transport properties and boundary conditions, while exposing the limits of earlier scalar or low-order closures.
Because it remains a diffusion approximation, however, we do not use it to fit the finite scale.
Instead, we fit the measured decay and in-plane MSD directly with anisotropic MC and use FDTD on an independent tomographic reconstruction as a separate check.
The ADE lengths reported here provide a post-retrieval interpretation of the fitted parameters in the familiar diffusion framework, with the aim of enabling a more direct comparison with previous determinations.

\begin{table*}[t]
\caption{Reported transport estimates for \textit{Cyphochilus} scales.
For \citeauthor{lee2020anisotropic}, \qty{5.16}{\micro\meter} is the depth of the tomographic core volume.
The present experiment and MC model use the same scale, while the FDTD calculation uses a separate whole-scale tomogram.}
\label{tab:literature}
\centering
\footnotesize
\setlength{\extrarowheight}{2pt}
\begin{tabularx}{\textwidth}{@{}p{0.11\textwidth}p{0.12\textwidth}cX p{0.22\textwidth}X@{}}
\toprule
Study & Scale thickness (\unit{\micro\meter}) & $\lambda$ (\unit{\nano\meter}) & Observable and model & Reported result (\unit{\micro\meter}) & Main limitation \\
\midrule
\citet{burresi2014bright} & \num{8.1+-0.2} & \num{810} & Decay time and total transmittance; isotropic diffusion & $\ell_{\text{iso}}^*=1.47(7)$; $f=0.61$ & Isotropic scalar fit; no directional retrieval \\
\citet{cortese2015anisotropic} & \num{7+-1.5} & \num{550} & Total transmittance and spatial profile; isotropic and anisotropic diffusion & $\ell_{\text{iso}}^*=0.9$--$1.6$; $\lxy^*/\lz^*\approx2$--$7$ & Transmission inversion is isotropic; profile ratio depends on thickness \\
\citet{jacucci2019coherent} & \num{7+-1} (assumed) & \num{635} & Coherent-backscattering cone; random-walk MC & $\lxy=1.40(9)$; $\lz=1.02(15)$ & Model predicts anisotropy for an isotropic medium; no boundary reflections \\
\citet{lee2020anisotropic} & \num{5.16} (core volume) & \num{900} & Tomographic optical simulations; anisotropic diffusion & $\ell_{zz}^{*\prime}=1.85$ & Closure not exact for direction-dependent scattering; degenerate parameter combinations \\
\addlinespace
This work (exp.) & \num{8.5+-0.5} & \num{820} & Decay time and in-plane MSD & $3D_x/v=11.1(7)$; $3D_y/v=7.6(12)$ & Finite-scale slopes; not bulk tensor components \\
This work (MC) & \num{8.5+-0.5} & \num{820} & Joint fit of decay time and MSD & Fit: $\tilde{\ell}^\ast_x=10.0(7)$, $\tilde{\ell}^\ast_y=9.1(10)$, $\tilde{\ell}^\ast_z=1.82(20)$; ADE: $\lt_x=8.2(5)$, $\lt_y=7.7(7)$, $\lt_z=2.0(2)$ & Fitted parameters and ADE-derived transport mean free paths are distinct \\
This work (FDTD) & \num{9.5+-1.1} (tomogram) & \num{820} & Maxwell simulation on intact-scale reconstruction & $3D_x/v=9.1(5)$; $3D_y/v=5.6(7)$ & Direct field simulation (mean over three illumination points); different specimen from literature \\
\bottomrule
\end{tabularx}
\end{table*}
\subsection{Transient imaging of a single scale}
\label{sec:tensor}

\begin{figure*}
	\centering
	\includegraphics{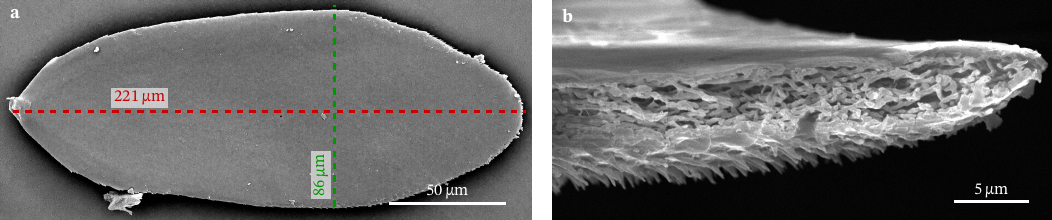}
\caption{The measured scale.
(a) Scanning electron micrograph of the single \textit{Cyphochilus} scale used for transient imaging, acquired after the optical measurements and rotated so that its long axis ($x$) is horizontal and its outline has the same orientation as in Figure~\ref{fig:frames}.
The dashed lines mark its length along $x$ (red, \qty{221}{\micro\meter}) and its width along $y$ (green, \qty{86}{\micro\meter}).
(b) Scanning electron micrograph of the fractured edge of a scale, showing the porous chitin network and the compact cortex across its thickness (the scale bar refers to the image plane).}
	\label{fig:sample}
\end{figure*}

\begin{figure*}
	\centering
	\includegraphics{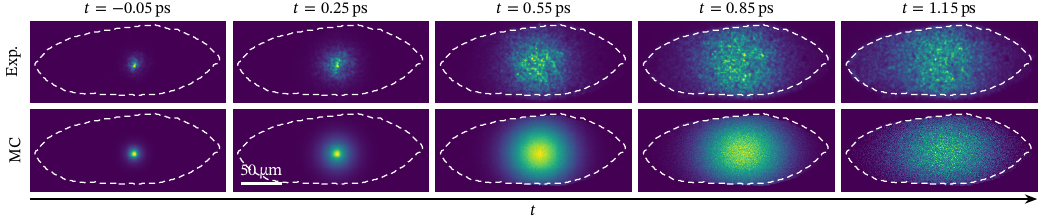}
\caption{Transient imaging of the light transmitted through a single \textit{Cyphochilus} scale at \qty{820}{\nano\meter} (top, sum of the co- and cross-polarized acquisitions) and corresponding anisotropic Monte Carlo simulation, convolved with the measured instrument response (bottom), at the same delays.
The frames show the whole scale over \qtyproduct{240 x 100}{\micro\meter}, rotated so that its long axis ($x$) is horizontal, and each is normalized to its own maximum.
The dashed lines mark the outline of the scale.
The delay between consecutive frames is $\upDelta t = \qty{0.3}{\pico\second}$.}
	\label{fig:frames}
\end{figure*}

We studied light transport through a single scale detached from the elytron of a \textit{Cyphochilus} beetle.
The scale is \qty{221}{\micro\meter} long and \qty{86}{\micro\meter} wide (Figure~\ref{fig:sample}a), and \qty{8.5+-0.5}{\micro\meter} thick, as measured by confocal profilometry (see Experimental Section).
The scale was illuminated at its center by a pulse at \qty{820}{\nano\meter} focused to a spot of about \qty{3}{\micro\meter} (FWHM), and the transmitted intensity was recorded at different delays with the optical gating setup described in our previous works \citep{pattelli2016spatio, pini2024experimental, pini2025anisotropic} (see Experimental Section).
A selection of the resulting transient images is shown in Figure~\ref{fig:frames}.
Within about \qty{1}{\pico\second}, the transmitted light spreads over the whole scale, with a markedly elongated profile along its long axis $x$.

\begin{figure*}
	\centering
	\includegraphics{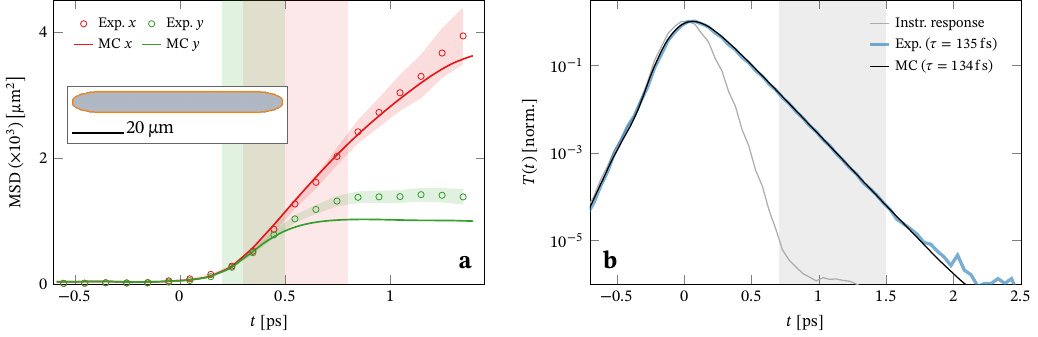}
\caption{Measured transport compared with the anisotropic Monte Carlo fit.
(a) Mean square displacement of the transmitted intensity along the long ($x$) and short ($y$) axes of the scale: experimental data (circles) and the Monte Carlo fit (solid lines, convolved with the measured instrument response).
Shaded areas on the data are the compounded uncertainty from the bivariate Gaussian fit, the choice of fit region and background, and the \qty{3}{\percent} uncertainty of the pixel-to-\unit{\micro\meter} conversion.
The shaded vertical bands mark the time windows used for the linear regressions along $x$ and $y$.
Inset: cross-section of the voxelized Monte Carlo volume across the scale at the injection point (network in gray, cortex in orange).
(b) Corresponding time-resolved total transmittance, normalized to its maximum; the gray curve is the measured instrument response, the same with which the simulated flux is convolved.
Decay times $\tau$ are fitted between 0.7 and \qty{1.5}{\pico\second} (shaded area).
In panel (a) the colors denote the long ($x$, red) and short ($y$, green) in-plane axes; in both panels the time origin of the Monte Carlo curves is matched to the experiment by the growth of the MSD.}
	\label{fig:expmc}
\end{figure*}

We fitted the transmitted profiles with bivariate Gaussians and measured the time-resolved transmittance with a photomultiplier tube (Figure~\ref{fig:expmc}).
After the initial transient, the MSD grows approximately linearly along both in-plane axes until the profile reaches the lateral scale boundaries.
From the slopes we obtain diffusion coefficients $D_i$, which we express as apparent transport mean free paths $3D_i/v$, with $v=c/n$ and $n=\num{1.18}$, returning \qty{11.1(7)}{\micro\meter} along $x$ and \qty{7.6(12)}{\micro\meter} along $y$.
The uncertainties include fit statistics, sensitivity to the fitting window, region and background, and an estimated \qty{3}{\percent} uncertainty in the pixel-to-\unit{\micro\meter} calibration.
The transmittance decays with a characteristic time $\tau=\qty{135}{\femto\second}$.

The MSD along $y$ reaches a plateau shortly after \qty{0.5}{\pico\second}, when the profile reaches the scale edges.
To retrieve scattering parameters, we performed anisotropic MC simulations using a voxelized model with the measured scale silhouette in the $xy$ plane and a thickness taper toward its edges.
The network was enclosed by a thin solid cortex on all sides, as indicated by SEM cross-sections (Figure~\ref{fig:sample}b).
The simulations also reproduce the illumination spot and collection numerical aperture, and we processed their frames using the same analysis as for the experiment.
The taper and constant central thickness are idealizations.
The real scale also has curved faces and local thickness variations, so the model is not expected to reproduce late-time lateral spreading exactly.

We describe scattering with a tensor coefficient whose principal axes align with the scale, together with a scalar Henyey--Greenstein asymmetry factor $g \approx 0.8$ estimated from the initial MSD transient \citep{pini2024experimental, pini2025anisotropic}.
Following generalized ADE notation \cite{pini2026generalized}, the MC fit uses \emph{effective} transport mean free paths $\tilde{\ell}^\ast_i=1/[\mu_{\text{s},i}(1-g)]$ to parameterize the scattering tensor.
In the generalized ADE, the transport mean free paths are instead defined as $\lt_i=3D_i/v=1/\muspi$.
Each $\lt_i$ depends on the full scattering tensor and $g$, so the fitted $\tilde{\ell}^\ast_i$ are not generally equal to the surrogate ADE-derived $\lt_i$ in anisotropic media \citep{pini2026generalized}.

The best joint fit gives $\tilde{\ell}^\ast_x=\qty{10.0(7)}{\micro\meter}$, $\tilde{\ell}^\ast_y=\qty{9.1(10)}{\micro\meter}$, and $\tilde{\ell}^\ast_z=\qty{1.82(20)}{\micro\meter}$, where the in-plane uncertainties combine those of the measured MSD slopes with the range of in-plane ratios compatible with the data (see below), and the out-of-plane one is dominated by the \qty{0.5}{\micro\meter} uncertainty on the scale thickness.
Applying the generalized ADE to the same scattering tensor gives bulk transport mean free paths of $\lt_x=\qty{8.2(5)}{\micro\meter}$, $\lt_y=\qty{7.7(7)}{\micro\meter}$, and $\lt_z=\qty{2.0(2)}{\micro\meter}$, with uncertainties propagated from those of the fitted parameters.
We fit the simulated transmittance and MSD directly, so that the slope values summarize their linear-growth regions and are not inverted as microscopic scattering parameters; these apparent lengths differ from the ADE values because the scale is only about four transport mean free paths thick along its normal, below the limit of validity of the diffusion approximation, so that the MSD of the transmitted light does not grow at the bulk diffusion rate, with lateral confinement adding a further deviation along $y$.

The simulated MSD plateau along $y$ saturates at a lower value than the measured one.
Because this late-time plateau is set by transport near the lateral boundaries, which the simplified tapered geometry captures only approximately, we use the early linear growth, rather than the plateau, to constrain in-plane scattering.

To assess the in-plane anisotropy, we swept $r=\tilde{\ell}^{\ast}_x/\tilde{\ell}^{\ast}_y$ while keeping the geometric mean $\tilde{\ell}^{\ast}_{xy}=(\tilde{\ell}^{\ast}_x\tilde{\ell}^{\ast}_y)^{1/2}=\qty{9.5}{\micro\meter}$ fixed and adjusting $\tilde{\ell}^{\ast}_z$ to preserve the decay time.
The measured slope ratio suggests weak in-plane scattering anisotropy, with the best overall agreement obtained for $r=\num{1.1+-0.1}$.

For the reflectance analysis, we use the angular average of the fitted effective transport mean free paths
\begin{equation}
\lavgt = \frac{1}{4\pi}\int_{4\pi}\frac{\odif{\Omega}}{\sum_i \hat{s}_i^2/\tilde{\ell}^{\ast}_i},
\label{eq:lavgmain}
\end{equation}
where $\hat{s}_i$ are direction cosines along the scale axes.
For the fitted tensor, this parameter average is $\lavgt=\qty{5.18}{\micro\meter}$, which gives a sense of how much the beetle structure penalizes in-plane scattering with respect to the normal direction.

\subsection{Structural anisotropy of the chitin network}
\label{sec:inplane}

\begin{figure*}
	\centering
	\includegraphics{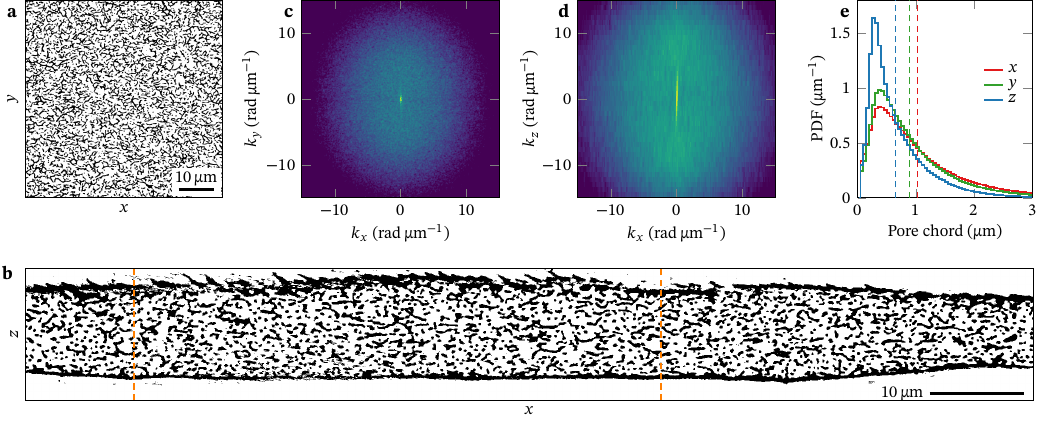}
\caption{Structural anisotropy of the chitin network in the tomographic reconstruction used for the FDTD simulations (\qty{50}{\nano\meter} voxels, chitin in black) \citep{burg2020xray}.
(a) Section at mid-thickness ($xy$ plane) over the largest square, \qtyproduct{56 x 56}{\micro\meter}, that lies inside the scale without reaching its edges; all the in-plane statistics are computed over this square.
(b) Section along the long axis at $y = 0$ ($xz$ plane), over the full thickness; the dashed lines mark the extent of the square along $x$.
(c) Power spectral density of the chitin--air indicator in the $xy$ plane, averaged over 30 planes within the central \qty{6}{\micro\meter} of the thickness, and (d) in the $xz$ plane, averaged over 56 planes; logarithmic scale over 2.5 decades.
(e) Distribution of the pore chord lengths along $x$, $y$ and $z$ within the same square and the central \qty{6}{\micro\meter} of the thickness; the dashed lines mark the mean values.
The network is longest along $x$, shorter along $y$ and shortest along $z$.
The mean chord lengths of the pores (chitin) are \qtylist{1.03;0.90;0.65}{\micro\meter} (\qtylist{0.46;0.41;0.30}{\micro\meter}) along $x$, $y$ and $z$.}
	\label{fig:tomo}
\end{figure*}

The anisotropy of the retrieved transport tensor can be put in relation with the structural anisotropy of the chitin network.
To this purpose, we analyzed the X-ray tomographic reconstruction of an intact \textit{Cyphochilus} scale published by \citeauthor{burg2020xray}, which we also used for the FDTD simulations discussed in the next section \citep{burg2020xray, burg2020dataset}.
Sections of the reconstruction parallel and perpendicular to the scale plane are shown in Figure~\ref{fig:tomo}a,b.
In order to avoid any contribution from the edges of the scale, all in-plane statistics were computed within the largest square region (\qtyproduct{56 x 56}{\micro\meter}) safely contained in the scale bulk.

The power spectral density of the chitin--air distribution is markedly anisotropic in the $xz$ plane, with most of the spectral weight concentrated along the $k_z$ direction (Figure~\ref{fig:tomo}d), confirming that the filaments are preferentially oriented parallel to the scale surface \citep{wilts2018evolutionary, lee2020anisotropic}.
A weaker but appreciable anisotropy is found also in the scale plane (Figure~\ref{fig:tomo}c).
The mean chord lengths of the pores along $x$, $y$ and $z$ are \qtylist{1.03;0.90;0.65}{\micro\meter}, respectively (Figure~\ref{fig:tomo}e), with similar proportions for the chitin filaments (\qtylist{0.46;0.41;0.30}{\micro\meter}).
The network is therefore most elongated along the long axis of the scale, and shortest along its thickness.

The out-of-plane structural anisotropy is consistent with the anisotropy of the bulk transport mean free paths, for which $\lxy^*/\lz^*$ is about 4.
On the other hand, as discussed in the previous section, the in-plane anisotropy of the measured diffusion rates is mostly due to lateral confinement, so the transient imaging measurements constrain the ratio of the fitted effective transport mean free paths $\tilde{\ell}^\ast_x/\tilde{\ell}^\ast_y$ only between 1 and about 1.2.
The value of 1.1 retrieved from the MC analysis is nonetheless consistent with the moderate in-plane structural anisotropy found in the tomographic reconstruction, where the mean pore chord along $x$ is \num{1.14} times longer than along $y$.
It should also be noted that the reconstruction refers to a different specimen from the one measured here, so that this comparison can only be qualitative.

\subsection{FDTD validation on the tomographic reconstruction}
\label{sec:fdtd}

All the determinations discussed so far, including our own, retrieve the scattering properties through a transport model, and therefore rely on its assumptions on the phase function, effective refractive index and boundary conditions.
To obtain an independent validation that does not require any of these assumptions, we solved Maxwell's equations directly on the tomographic reconstruction of the scale published by \citeauthor{burg2020xray}, using the FDTD method (see Experimental Section) \citep{burg2020xray, burg2020dataset}.
The simulation reproduces the experimental illumination with a focused pulse at \qty{820}{\nano\meter}, and records the transmitted field over the whole lateral extent of the scale.
The reconstruction natively includes the thin outer cortex of the scale.
The simulation contains no free parameters.

\begin{figure*}
	\centering
	\includegraphics{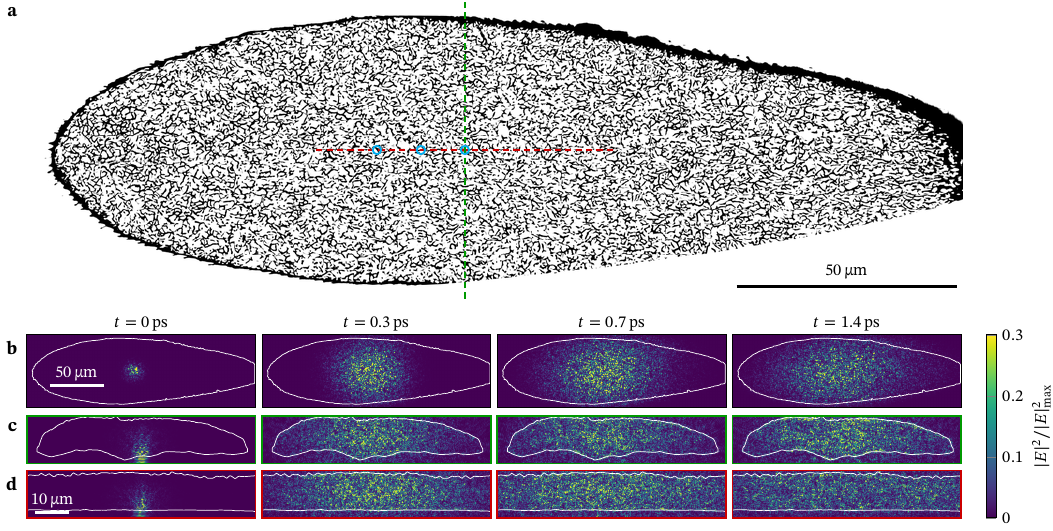}
\caption{FDTD simulation on the X-ray tomographic reconstruction of a \textit{Cyphochilus} scale \citep{burg2020xray}.
(a) Permittivity of the reconstruction on the mid-thickness plane (chitin in black, $n_\text{chitin} = 1.56$), with the three illumination points used for the MSD statistics (open circles, displaced by \qtylist{0;-10;-20}{\micro\meter} along the long axis) and the two thickness sections shown in (c) and (d).
(b) Transmitted intensity $|E|^2$ on the output plane.
(c) Intensity on the thickness section along the short axis ($x = \qty{-6.75}{\micro\meter}$, green) and (d) along the long axis ($y = 0$, red), shown over the same \qty{67.6}{\micro\meter} range centered on the illumination point; light is incident from below.
The white lines in (b)--(d) mark the outline of the scale.
Times are measured from the arrival of the ballistic pulse.
Each map is normalized to its own maximum and displayed on a linear scale saturated at 0.3.
Sections (c) and (d) share the same scale and are shown with their true aspect ratio.}
	\label{fig:fdtdfields}
\end{figure*}

Snapshots of the transmitted intensity on the output plane and on two sections through the thickness of the scale are shown in Figure~\ref{fig:fdtdfields}.
The sections show that light spreads laterally over distances much larger than the scale thickness, while remaining confined within the scale, providing a direct visualization of the strong transport anisotropy between the in-plane and out-of-plane directions.

\begin{figure*}
	\centering
	\includegraphics{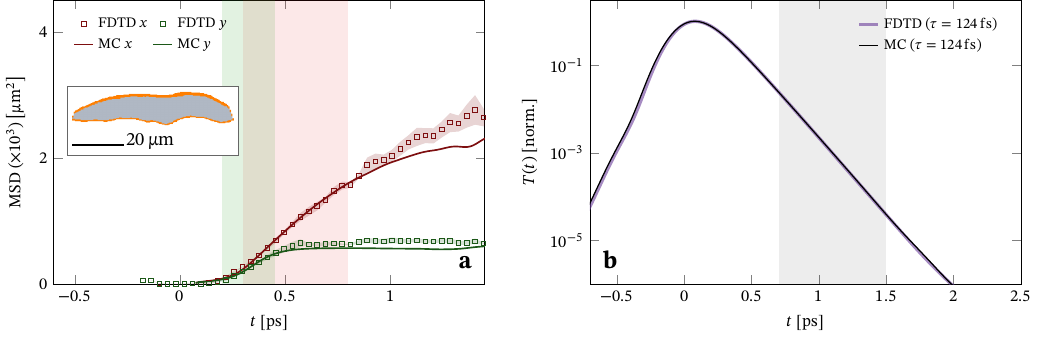}
\caption{Anisotropic Monte Carlo simulation compared against the parameter-free FDTD simulation on the tomographic reconstruction.
(a) Mean square displacement of the transmitted intensity along the long ($x$) and short ($y$) axes of the scale for the FDTD simulation (squares: one illumination point; the shaded band is $\pm1$ standard deviation over three illumination points), and for the Monte Carlo simulation on the reconstructed scale that reproduces it (solid lines, $\tilde{\ell}^\ast = (8.5, 6.5, 1.7)\,\unit{\micro\meter}$, convolved with the FDTD source pulse).
The shaded vertical bands mark the regression windows (see Experimental Section).
Inset: cross-section of the voxelized Monte Carlo volume across the scale at the injection point (network in gray, cortex in orange; voxels of $0.55 \times 0.55 \times 0.25$~\unit{\micro\meter}); same scale as the inset of Figure~\ref{fig:expmc}a.
(b) Corresponding time-resolved transmittance for the same illumination point as the squares in (a); the Monte Carlo curve is convolved with the same instrument response and FDTD source pulse as the target, so that the two are comparable on peak and rise.
Decay times $\tau$ are fitted between 0.7 and \qty{1.5}{\pico\second} (shaded area).
In panel (a) the colors denote the long ($x$, red) and short ($y$, green) in-plane axes; in both panels the time origin of the Monte Carlo curves is matched to the reference by the growth of the MSD.}
	\label{fig:fdtd}
\end{figure*}

The simulated MSD was obtained from bivariate Gaussian fits of the transmitted intensity, as for the experiment, while the time-resolved transmittance was obtained from the total transmitted flux convolved with the measured pulse (Figure~\ref{fig:fdtd}).
To estimate the statistical variability of the in-plane lengths over different realizations of the disorder, we repeated the simulation displacing the illumination point by \qtylist{10;20}{\micro\meter} along the long axis of the scale, so that the beam probes three essentially independent regions of the network, and analyzed the three runs identically.
The simulated decay time for this scale is $\tau = \qty{123(1)}{\femto\second}$, while the apparent transport mean free paths obtained from the simulated MSD slopes are $3D_x/v = \qty{9.1(5)}{\micro\meter}$ and $3D_y/v = \qty{5.6(7)}{\micro\meter}$ (mean and standard deviation over the three realizations).
Both lengths are smaller than the experimental ones, by about \qty{18}{\percent} along $x$ and \qty{26}{\percent} along $y$.
The reconstructed scale is a different specimen and is also narrower than the measured one (about \qty{62}{\micro\meter} against \qty{86}{\micro\meter}), which lowers the in-plane MSD through the lateral confinement discussed above, most strongly along the short axis.
Despite the different lateral dimensions of the two scales, both the transport-model analysis and the independent FDTD calculation reproduce a comparable anisotropic pattern, with fast in-plane spreading and slow transport along the normal.
Running the anisotropic MC model on the same reconstructed scale, we find that a single set of parameters $\tilde{\ell}^\ast = (8.5, 6.5, 1.7)\,\unit{\micro\meter}$ reproduces the FDTD MSD and time-resolved transmittance simultaneously (Figure~\ref{fig:fdtd}).
This fit also constrains the out-of-plane parameter, which the in-plane displacements alone cannot access, to $\tilde{\ell}^\ast_z \approx \qty{1.7}{\micro\meter}$, consistent with the value retrieved from the experiment.

To obtain the reflectance and the transmittance in absolute terms, and at the same time to test the effect of the asymmetry between the two faces of the scale, we repeated the simulation with the scale illuminated from the opposite side and with flux monitors added on the source side.
At \qty{820}{\nano\meter}, we obtain $T = 0.316$ and $R = 0.649$, both flat to within \qty{0.2}{\percent} over the pulse bandwidth.
The transmittance is close to the value $T = \num{0.30(1)}$ measured by \citeauthor{burresi2014bright} with an integrating sphere at \qty{810}{\nano\meter} \citep{burresi2014bright}.
Since neither chitin nor air absorbs at this wavelength, the \qty{3.6}{\percent} missing from $R + T = 0.964$ is the light that leaves the scale through its lateral edges, that is, the fraction guided in the plane.

Illuminating the scale from the opposite face changes the decay time by \qty{1}{\percent} and the finite-scale MSD-derived lengths by \qty{4}{\percent}.
Both changes are smaller than the spread obtained by moving the fit window, so the asymmetry between the two faces, including the outer cortex, does not measurably affect the retrieved parameters.

\subsection{Anisotropy as a redistribution of the scattering strength}
\label{sec:sweep}

The fit yields a strongly anisotropic scattering tensor, and it is therefore interesting to evaluate how much of the reflectance can be attributed to the anisotropy of the network alone.
In a structurally anisotropic medium, the out-of-plane diffusion rate depends on all components of the scattering tensor, and the same holds for the boundary conditions \citep{pini2024diffusion, pini2026generalized}.
For this reason, $\tilde{\ell}^\ast_z$ cannot be considered as an independent parameter, and a more meaningful question is how a given amount of scattering should be distributed among different directions.

\begin{figure}
	\centering
	\includegraphics{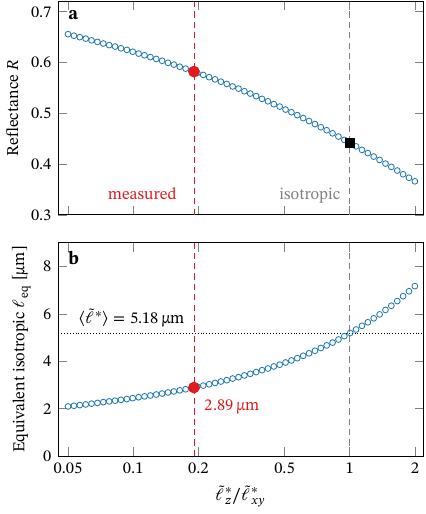}
\caption{Reflectance at fixed angular average of the fitted effective transport mean free paths.
(a) Total reflectance of an \qty{8.5}{\micro\meter} slab ($n = 1.18$, normal incidence) computed by anisotropic MC as a function of the uniaxial ratio $\lzt/\lxyt$, at fixed $\lavgt=\qty{5.18}{\micro\meter}$.
The red dot marks the uniaxial approximation of the fitted tensor ($\lxyt=\qty{9.5}{\micro\meter}$, $\lzt=\qty{1.82}{\micro\meter}$); the black square marks the isotropic slab with the same parameter average.
(b) Isotropic-slab effective transport mean free path parameter $\ell_\text{eq}$ giving the same reflectance, obtained from an MC sweep; the dotted line marks $\lavgt$.
Each point uses $10^{7}$ photons.}
	\label{fig:sweep}
\end{figure}

To isolate the effect of directional redistribution in a controlled MC comparison, we approximated the fitted tensor as uniaxial, with $\lxyt = (\tilde{\ell}^\ast_x\tilde{\ell}^\ast_y)^{1/2} = \qty{9.5}{\micro\meter}$ and $\lzt = \qty{1.82}{\micro\meter}$.
The angular average of these effective transport mean free path parameters is $\lavgt = \qty{5.18}{\micro\meter}$, within \qty{0.02}{\percent} of that for the full retrieved tensor.
We then computed the total reflectance of an \qty{8.5}{\micro\meter}-thick slab ($n = 1.18$, $g = 0.8$) for different values of $\lzt/\lxyt$ (Figure~\ref{fig:sweep}a).
As in the fit, the scattering coefficients are $\mu_{\text{s},i}=1/[\tilde{\ell}^\ast_i(1-g)]$, and the fitted configuration has $\lzt/\lxyt=0.19$.

The reflectance increases from $R=0.44$ in the isotropic case ($\tilde{\ell}^\ast_i=\lavgt$ along all directions) to $R=0.58$ at $\lzt/\lxyt=0.19$, quantifying how the directional distribution of scattering affects reflectance.

We also found the effective transport mean free path parameter $\ell_\text{eq}$ for an isotropic slab that gives the same reflectance as each anisotropic configuration (Figure~\ref{fig:sweep}b).
It is $\lavgt$ for the isotropic case and $\qty{2.89}{\micro\meter}$ for the fitted anisotropy, a factor of 1.8 shorter.

Even though not directly applicable to the actual morphology of the network, where this ``scattering budget'' redistribution is not a structural parameter that can be varied independently, this result provides a tangible quantification of how out-of-plane anisotropy can contribute to enhancing total reflectance.

\section{Conclusion}
\label{sec:conclusions}

In this work, we measured time- and space-resolved transmitted light from one \textit{Cyphochilus} scale and fitted an anisotropic scattering tensor with Monte Carlo simulations.
Measuring simultaneously the time-resolved transmittance and the in-plane spreading of light on the same specimen overcomes the degeneracy that affects the inversion of a single observable, which, together with inconsistent model assumptions and different wavelengths, filling fractions and boundary treatments, accounts for the spread of the values reported in the literature.
The retrieved tensor, independently supported by parameter-free FDTD simulations on a tomographic reconstruction, corresponds to bulk transport mean free paths of \qtylist{8.2(5);7.7(7)}{\micro\meter} in the scale plane and \qty{2.0(2)}{\micro\meter} along its normal. The out-of-plane value is about four times shorter than the in-plane ones, an anisotropy that the scalar isotropic-equivalent values reported in earlier work could not resolve.
In a controlled MC comparison, redistributing scattering toward the normal produces a reflectance gain comparable to that achieved by nearly halving the effective transport mean free path of an isotropic slab.

Several aspects remain open for future investigation.
The present measurements were performed at a single wavelength; the spectral dependence of the transport tensor remains to be measured to fully characterize the broadband whiteness of the scale.
More generally, our results highlight the importance of accounting for structural anisotropy in the characterization of scattering materials, where the use of an isotropic model can lead to substantial errors even when only the out-of-plane transport properties are of interest \citep{pini2024experimental}.
Thus, we have shown that the reflectance of a thin scatterer depends on the directional distribution of scattering as well as on its strength, which makes structural anisotropy a design parameter for thin broadband reflectors \citep{utel2019optimized, haataja2023topological}.

\section{Experimental Section}

\subsection*{Sample preparation}
Intact scales were detached by gently scraping the elytron of a \textit{Cyphochilus} beetle with a needle onto a microscope glass slide, to which they adhered by electrostatic forces.
The slide was mounted vertically between the illumination and collection objectives and translated with a motorized stage under defocused illumination until a single scale was found and centered on the optical axis, after which the probe beam was focused at its center.
The probe power was limited to \qty{35}{\milli\watt} to avoid damaging the scale.
Scanning electron micrographs were acquired with a Hitachi FlexSEM 1000, at \qty{10}{\kilo\volt} for the measured scale after the optical measurements and at \qty{15}{\kilo\volt} for fractured scales (Figure~\ref{fig:sample}). Height profiles were acquired with a laser-scanning confocal microscope (Keyence VK-X, 50$\times$ objective).

\subsection*{Time- and space-resolved transient imaging}
Transient imaging measurements were performed with the optical gating setup described in detail in previous works \citep{pattelli2016spatio, pini2024experimental, pini2025anisotropic}.
Briefly, a probe pulse at \qty{820}{\nano\meter} with a duration of about \qty{150}{\femto\second} is focused on the sample, and the transmitted light is collected with a microscope objective (Mitutoyo Plan Apo NIR 20$\times$, NA 0.42) and recombined with a gate pulse at \qty{1525}{\nano\meter} on a $\beta$-barium borate crystal, where a sum-frequency signal is generated only within the temporal overlap between the two pulses.
The gate beam is expanded over the whole crystal surface to ensure a uniform up-conversion efficiency over the field of view, and the up-converted signal is imaged on a CCD camera with an effective pixel size of \qty{0.55}{\micro\meter} on the sample.
A motorized delay stage is used to scan the relative delay between probe and gate.
Frames were acquired at 20 delays between \qtylist{-0.55;1.35}{\pico\second} with a step of \qty{0.1}{\pico\second}, each with 10 accumulations and integration times between \qtylist{0.05;20}{\second} adjusted to the signal level.
At each delay, images were acquired in both co- and cross-polarized linear configurations, and summed to obtain the total transmitted intensity.
The time-resolved transmittance was measured with a photomultiplier tube with a step of \qty{50}{\femto\second} \citep{pini2024experimental}, and the instrument response was obtained from the cross-correlation of the probe and gate pulses.

\subsection*{Extraction of the mean square displacement}
The frames were rotated to align the long axis of the scale with the $x$ axis, and fitted with bivariate Gaussian distributions with a common orientation angle for the whole stack, to retrieve the MSD along $x$ and $y$ as $w_i^2 = 2\sigma_i^2$ \citep{pini2024diffusion, pini2024experimental}.
The diffusion coefficients were obtained from a linear regression of the MSD growth rate between \qtylist{0.30;0.80}{\pico\second} along $x$ and between \qtylist{0.20;0.50}{\pico\second} along $y$, where the latter window was limited by the onset of the lateral confinement.
The time origin was determined by fitting the time-resolved transmittance with the measured instrument response.
The uncertainties on the lengths obtained from the MSD slopes combine the statistical error of the regression, the variation obtained by changing the fit window, region of interest and background subtraction, and a \qty{3}{\percent} uncertainty on the pixel-to-\unit{\micro\meter} calibration.
The same procedure was applied to the simulated MC and FDTD frames, after matching the time origin of the FDTD frames to the experiment on the growth of the MSD. Since the reconstructed scale is significantly narrower and its MSD along $y$ saturates earlier, the $y$ window for the FDTD was set to \qtylist{0.20;0.45}{\pico\second}.

\subsection*{Anisotropic Monte Carlo simulations}
MC simulations were performed with the open-source package PyXOpto \citep{naglic2021pyxopto, naglivc2024massively}, which supports tensor scattering coefficients.
The scale was modeled as a voxelized slab with the top-view silhouette of the measured scale and a total thickness of \qty{8.5}{\micro\meter}, equal to the thickness measured by profilometry (\qty{8.5+-0.5}{\micro\meter}).
The network has an effective refractive index of $n = 1.18$, as estimated from effective-medium theory for the chitin network, no absorption, and a Henyey--Greenstein phase function with $g = 0.8$.
The network is enclosed by a \qty{0.5}{\micro\meter} layer of compact cortex, and the total thickness decreases toward the edges, as in the tomographic reconstruction.
The illumination spot and the collection numerical aperture were set to reproduce the experimental conditions, and the simulated frames were convolved with the measured instrument response before the analysis.
The transmitted intensity was recorded on a time grid with a step of \qty{20}{\femto\second}, and each simulation was performed with \num{e9} photon packets.
The in-plane anisotropy was explored at a fixed $\tilde{\ell}^\ast_{xy} = \qty{9.5}{\micro\meter}$ for ratios $\tilde{\ell}^\ast_x/\tilde{\ell}^\ast_y$ between 1 and 2, with $\tilde{\ell}^\ast_z$ adjusted to keep the decay time unchanged.
For the comparison with the FDTD (Figure~\ref{fig:fdtd}), the voxel volume was built from the same tomographic reconstruction, with the network enclosed between the two faces of the compact cortex, treated as above.
For the reflectance calculations of Section~\ref{sec:sweep}, laterally infinite slabs with a thickness of \qty{8.5}{\micro\meter} and $g = 0.8$ were simulated with \num{e7} photon packets per configuration.

\subsection*{FDTD simulations}
FDTD simulations were performed with Tidy3D (Flexcompute) on the X-ray tomographic reconstruction of an intact \textit{Cyphochilus} scale by \citet{burg2020xray, burg2020dataset}.
The binary chitin--air reconstruction, with a voxel size of \qty{25}{\nano\meter}, was cropped to \qty{14}{\micro\meter} around the scale along the thickness direction (the scale itself is \qty{9.5+-1.1}{\micro\meter} thick in the central \qtyproduct{50 x 50}{\micro\meter} region, outer cortex to outer cortex) and block-averaged to a \qty{50}{\nano\meter} grid, assigning to each cell a permittivity linear in the local chitin volume fraction ($n_\text{chitin} = 1.56$).
This grid step corresponds to about $\lambda/16$ in vacuum and $\lambda/10$ in chitin, which is sufficient to resolve the field in the network.
The computational domain, $\qtyproduct{17 x 67.5 x 212.5}{\micro\meter}$, was discretized on a uniform grid and terminated by perfectly matched layers on all sides.
The scale was illuminated by a Gaussian beam with a waist of \qty{2}{\micro\meter} and a pulse duration of \qty{150}{\femto\second} at \qty{820}{\nano\meter}, and the electric field was recorded on a plane beyond the output surface over the whole lateral extent of the scale, as well as on two sections through the thickness.
The field on the output plane was filtered with the collection numerical aperture of the experiment (0.42), as for the MC detector.
The MSD was obtained from bivariate Gaussian fits of $|E|^2$ binned to \qty{1.1}{\micro\meter} pixels, as the experimental frames after $2 \times 2$ binning, and the time-resolved transmittance from the total transmitted flux convolved with the measured pulse.
The total transmittance was normalized to a reference simulation without the scale.
The simulation, with about \num{2e9} grid cells, was run for \qty{2.8}{\pico\second} on the Tidy3D cloud solver, with the field and flux monitors recorded over the first \qty{2.5}{\pico\second}.
The statistical variability of the in-plane lengths was estimated from three runs that differ only in the position of the illumination point, displaced by \qtylist{0;-10;-20}{\micro\meter} along the long axis of the scale within its central region, each analyzed identically; the mean and standard deviation over the three runs are reported in the main text, and the band in Figure~\ref{fig:fdtd}a spans $\pm1$ standard deviation.

A second simulation was run with the same grid, source and monitors, with the reconstruction mirrored along the thickness direction so that the light enters through the opposite face of the scale, and with additional monitors on the source side.
The positions of the source and of the transmission monitor are unchanged, so that the two runs remain directly comparable.
Reflectance and transmittance were obtained from frequency-domain flux monitors, which the solver normalizes to the spectrum of the source.

\subsection*{Structural analysis of the tomographic reconstruction}
Power spectral densities were computed from the chitin--air indicator function after mean subtraction and Hann windowing, and averaged over 30 planes parallel to the scale surface within its central \qty{6}{\micro\meter}, and over 56 and 28 planes perpendicular to it along the $x$ and $y$ directions, respectively.
The chord-length distributions of Figure~\ref{fig:tomo}e were obtained from the lengths of the uninterrupted pore and chitin segments along each axis, discarding those truncated by the boundaries of the analyzed volume.

\medskip
\textbf{Acknowledgements} \par
The authors thank Lorenzo Cortese for fruitful discussion.
The authors also thank Flexcompute Inc.\ for a free group license of Tidy3D, which provided the computational credits for the FDTD simulations.
This work was partially funded by the European Union's NextGenerationEU Programme with the I-PHOQS Research Infrastructure [IR0000016, ID D2B8D520, CUP B53C22001750006] ``Integrated infrastructure initiative in Photonic and Quantum Sciences''.
L.P.\ acknowledges the CINECA award under the ISCRA initiative, for the availability of high performance computing resources and support (ISCRA-C ``ARTTESC2'').
During the preparation of this work the authors used Claude (Anthropic) to assist with the analysis and simulation scripts, the preparation of figures from the measured and simulated data, language editing of the manuscript, and the verification of references. The authors reviewed and edited all output and take full responsibility for the content of the publication.

\medskip
\textbf{Conflict of Interest} \par
The authors declare no conflict of interest.

\medskip
\textbf{Author Contributions} \par
E.P.: Methodology, Investigation, Software, Formal analysis, Visualization, Writing -- original draft.
V.S.: Investigation (electron and optical microscopy, sample preparation).
S.S.: Investigation (electron and optical microscopy, sample preparation).
S.D.: Investigation (electron and optical microscopy, sample preparation).
D.S.W.: Supervision, Writing -- review \& editing.
L.P.: Conceptualization, Supervision, Writing -- review \& editing.

\medskip
\textbf{Data Availability Statement} \par
The experimental data and the analysis scripts that support the findings of this study are available from the authors upon reasonable request.
The implementation of the generalized anisotropic diffusion equation is openly available on \url{https://github.com/epini/ADE} \citep{pini2026generalized}.
Anisotropic Monte Carlo simulations have been performed using the open-source software tool \url{https://github.com/xopto/pyxopto}, and the FDTD simulations with the commercial solver Tidy3D (Flexcompute, \url{https://www.flexcompute.com/tidy3d/}).
The X-ray tomographic reconstruction used for the structural analysis and the FDTD simulations was published by \citet{burg2020xray}; the corresponding dataset is publicly available under a CC BY 4.0 license \citep{burg2020dataset}.

\medskip

\bibliography{main}

\end{document}